\documentclass[
  aps, prd, twocolumn, superscriptaddress, nofootinbib, showpacs, floatfix
]{revtex4-2}

\usepackage{graphicx}
\usepackage{amsmath}
\usepackage{amssymb}
\usepackage{booktabs}

\usepackage[dvipsnames]{xcolor}

\definecolor{myblue}{HTML}{1F4E79}
\definecolor{myteal}{HTML}{008C95}
\definecolor{linkblue}{HTML}{0070C0}
\definecolor{citeblue}{HTML}{4169E1}
\definecolor{pvred}{HTML}{CC0000}
\newcommand{\pv}[1]{#1}
\definecolor{newink}{HTML}{CC0000}
\newcommand{\nc}[1]{#1}

\usepackage[
    colorlinks=true,
    citecolor=myteal,
    linkcolor=myteal,
    urlcolor=citeblue
]{hyperref}

\usepackage{placeins}

\newlength{\mvcolA}
\newlength{\mvcolB}

\newcommand{\nue}{\nu_e}
\newcommand{\numu}{\nu_\mu}
\newcommand{\nuebar}{\bar{\nu}_e}

\newcommand{\R}{R}

\newcommand{\dcp}{\delta_{\rm CP}}
\newcommand{\Ar}{{}^{40}\mathrm{Ar}}

\begin{document}

\title{Model dependence of the $\nue/\numu$ cross-section ratio in
       resonant pion production on argon at DUNE energies}

\author{Subrajit Puhan}
\email{subrajit.puhan@niser.ac.in}
\affiliation{National Institute of Science Education and Research,
             Bhubaneswar, Khurda, Odisha 752050, India}
\affiliation{Homi Bhabha National Institute, Training School Complex, Anushakti Nagar, Mumbai 400094, India}

\begin{abstract}
The difference between the charged-lepton masses makes neutrino--nucleus
cross sections depend on flavour, which can bias the predicted
electron-neutrino appearance rate in the DUNE far detector. \pv{How strongly the cross-section ratio} \(R=\sigma_{\nu_e}/\sigma_{\nu_\mu}\) \pv{on argon depends on the interaction model at DUNE energies is examined here, focusing on resonant pion production,} which has so far remained relatively unexplored.
Using the GENIE and NuWro event generators, \pv{the resonance, quasielastic, meson-exchange and nuclear ground-state models are varied against the DUNE base configuration and the resulting spread is measured in the ratio} \(R\). The
largest spread in the flux-averaged ratio is \(1\%\), from the resonance
models; most of it comes from Rein--Sehgal, which omits the charged-lepton
mass effects, and the two GENIE models that include them differ by only
\(0.41\%\). The phase space accessible only to electron neutrinos holds just
\(0.54\%\) of the \(\nu_e\) cross section but carries \(45.8\%\) of the
flavour excess under the DUNE appearance flux, the remainder lying where
both flavours can reach. Most variations largely cancel in the ratio,
passing less than \(10\%\) of their cross-section change into it.
\pv{Propagated into the oscillation fit, energy-dependent variations are found to bias} the fitted \(\delta_{\rm CP}\) more than
constant shifts of the same size, reaching \(1.5^\circ\) and appearing as a
shift in the fitted phase rather than a loss of sensitivity, so the effects
on CP-violation discovery and on the \(\theta_{23}\) octant stay small. The
energy dependence of the ratio therefore matters more than its overall size,
although all the effects \pv{found here} are small compared with the uncertainties
DUNE already considers.
\end{abstract}

\begingroup
\hypersetup{urlcolor=myteal}
\maketitle
\endgroup

\section{Introduction}
\label{sec:intro}
Current and future long-baseline (LBL) neutrino experiments are designed to make precise measurements of neutrino oscillation parameters, thereby addressing some of the outstanding questions in particle physics. One of the primary goals of such an LBL experiment, the Deep Underground Neutrino Experiment (DUNE), is to determine these oscillation parameters, particularly the leptonic CP-violating phase, $\delta_{\rm CP}$, which could provide important insights into the origin of the matter--antimatter asymmetry in the Universe. DUNE will measure the oscillated $\nu_e$ rate from a relatively pure $\nu_\mu$ beam by comparing the neutrino energy spectra measured at its near (ND) and far (FD) detectors~\cite{DUNE_CDR,DUNE_TDR_II}. The predicted electron-neutrino appearance spectrum at the FD depends not only on the oscillation probability but also on the neutrino interaction cross sections and detector response. The complex nature of neutrino interactions with target nuclei makes uncertainties in neutrino--nucleus interaction modelling a major source of systematic uncertainty in oscillation parameter measurements~\cite{DolanReview}. The ND~\cite{DUNE_ND}, whose event sample is dominated by $\nu_\mu$ interactions, provides constraints on the neutrino flux and interaction model.

More precisely, to predict the FD $\nu_e$ event spectrum, experiments often rely on data-driven near-to-far extrapolation methods in which the statistically dominant $\nu_\mu$ charged-current interaction sample from the ND is used to constrain the prediction. In this process, the ratio
\begin{equation}
    R(E_\nu) = \frac{\sigma_{\nu_e}(E_\nu)}{\sigma_{\nu_\mu}(E_\nu)},
    \label{eq:Rdef}
\end{equation}
provides a connection between the interaction cross sections of the two neutrino flavours. An accurate understanding of this ratio is therefore essential for reliable neutrino oscillation measurements. The difference between the charged-current cross sections of these two flavours primarily arises from the distinct charged-lepton masses, which affect the available phase space and the leptonic contribution to the interaction cross section, along with radiative corrections~\cite{DayMcFarland}. Any mis-modelling of these effects can bias the predicted electron-neutrino event rate and, consequently, affect the precision of neutrino oscillation measurements. Measurements of neutrino--argon cross sections remain limited~\cite{MicroBooNE_nue}, so the flavour ratio is at present constrained largely by modelling rather than by data; electron-scattering measurements on argon~\cite{ArElectronScattering} and generator studies of pion production on argon~\cite{PionProductionAr} provide complementary constraints on the nuclear response.

Flavour-dependent differences in neutrino interaction cross sections have previously been investigated in the quasi-elastic (QE) region by Day and McFarland~\cite{DayMcFarland}, while lepton-mass effects in resonance-induced pion production have also been studied in the context of single-nucleon interactions~\cite{GraczykSobczyk}. More recently, Dieminger \textit{et al.} investigated the model dependence of flavour-dependent cross-section ratios arising from nuclear effects in the QE region and their implications for neutrino oscillation sensitivities at Hyper-Kamiokande (Hyper-K) and the European Spallation Source neutrino Super Beam (ESS$\nu$SB)~\cite{Dieminger}. Motivated by these studies, the present work extends this investigation to resonant pion production, quantifying the model dependence of the $\nu_e/\nu_\mu$ cross-section ratio across different interaction models and neutrino event generators, and examining its impact on the oscillation sensitivity of DUNE. \pv{In addition to resonance production, the model dependence of the ratio arising from the initial nuclear state, quasi-elastic interactions and meson-exchange currents (MEC) is also investigated.} The propagation of interaction-model uncertainties into DUNE's oscillation measurements has been studied for nuclear effects~\cite{NaguEtAl}, for the cross section more broadly~\cite{CoyleLiMachado} and specifically for two-particle--two-hole models~\cite{MEC2p2h_DUNE}; the phenomenology of different cross-section models at DUNE has also been examined in Ref.~\cite{PuhanEtAl}.

Resonance production is the primary focus of this study, given its relevance at the few-GeV energies characteristic of the DUNE neutrino flux, which peaks around 2.5 GeV~\cite{DUNE_CDR}. Single-pion production remains among the less well-constrained channels in this energy range~\cite{AlvarezRuso}. Although the charged-lepton mass difference leads to distinct kinematic phase spaces for $\nu_e$ and $\nu_\mu$ interactions, a substantial region is accessible to both flavours. However, the model dependence of the flavour-dependent cross-section ratio for resonance production on argon at DUNE-relevant energies remains relatively unexplored.

\pv{In this work, the energy dependence of the} $\nu_e/\nu_\mu$ cross-section ratio for different interaction models implemented in the GENIE~\cite{GENIE} and NuWro~\cite{NuWro} \pv{neutrino event generators is investigated. The corresponding flux-integrated ratios are also evaluated using the DUNE neutrino flux.} Particular attention is given to the extent to which variations in individual interaction models cancel when forming the cross-section ratio. \pv{Furthermore, the contribution of the electron-only phase space is examined,} which is kinematically inaccessible to muon-neutrino
interactions at the same incident energy. Although this region constitutes a small fraction of the total electron-neutrino cross section, \pv{the results indicate that it accounts for} a substantial fraction of the integrated flavour excess. \pv{Finally, the implications of the model variations in the cross-section ratio for DUNE oscillation sensitivities are examined, including} $\delta_{\rm CP}$ bias due to model uncertainty, CP-violation discovery and $\theta_{23}$ octant sensitivity.

The paper is organised as follows. Section~\ref{sec:method} describes the
neutrino event generators and interaction models used in this study, along
with the framework adopted to evaluate the impact of cross-section ratio
variations on oscillation sensitivities. Section~\ref{sec:results} presents
the results, beginning with the energy dependence of the flavour-dependent
cross-section ratio and the contribution of the electron-only phase
space. It then discusses the model dependence of the ratio and the
cancellation of interaction-model variations, followed by their impact
on DUNE oscillation physics. Section~\ref{sec:discussion} summarises the main findings and presents \pv{the} conclusions. Additional details are provided in the
appendices.
\section{Method}
\label{sec:method}
\subsection{Event Generators and Interaction Models}

Two neutrino event generators, GENIE and NuWro, are used in this study to investigate the model dependence of neutrino interaction cross sections within different simulation frameworks.

\textbf{GENIE:} \pv{GENIE version 3.06.00~{\cite{GENIE}} is used with the \texttt{AR23\_20i\_00\_000} tune as the baseline configuration for this study.} In a resonance (RES) interaction, an incoming neutrino interacts with a nucleon, exciting it to a short-lived baryon resonance state, which subsequently decays, often producing a pion. \pv{Three resonance-production prescriptions are considered:} Rein--Sehgal (RS)~\cite{ReinSehgal}, Berger--Sehgal (BS)~\cite{BergerSehgal} and Kuzmin--Lyubushkin--Naumov (KLN)~\cite{KLN}. \pv{Taking BS as the baseline prescription, it is replaced with RS and KLN while the remaining generator configuration is kept unchanged.} \pv{This isolates the effect of changing the resonance-production model on the flavour-dependent cross-section ratio.}

For charged-current quasielastic (QE) interactions, \pv{the} Llewellyn--Smith (LS)~\cite{LlewellynSmith}, superscaling approximation \nc{(SuSAv2)}~\nc{\cite{SuSAv2_QE, SuSAv2, SuSAv2_GENIE}} and Hartree--Fock continuum random phase approximation (HF-CRPA)~\cite{CRPA1, CRPA2, Jachowicz} \pv{models are considered, and their predictions compared with the Valencia model used as the baseline in this configuration.} For meson-exchange current (MEC) interactions, \pv{the Valencia model~\cite{Nieves} is compared with SuSAv2~\cite{SuSAv2}.} \pv{The dependence on the nuclear ground-state description is also investigated, by considering} the local Fermi gas (LFG)~\cite{Nieves}, global Fermi gas (GFG), Bodek--Ritchie (BR)~\cite{BodekRitchie} and effective spectral function (ESF)~\cite{ESF} models.

\textbf{NuWro:} \pv{NuWro~\cite{NuWro} also serves as an independent neutrino event generator,} which provides a different implementation of neutrino--nucleus interactions and nuclear effects. The interaction models and nuclear ground-state descriptions considered in NuWro are also varied to investigate their impact on the calculated cross-section ratio. The complete list of model variations considered in both generators is summarised in Table~\ref{tab:model_variations}.

Every spread is calculated for two cases: (i) a flat $0.2$--$10$~GeV incident spectrum, and (ii) the DUNE $\nu_e$ appearance flux. Comparing the two isolates the effect of the DUNE flux weighting on the ratio and on the spread.

\begin{table*}[t]
\centering
\caption{Summary of interaction-model and nuclear ground-state
variations considered in GENIE and NuWro.}
\label{tab:model_variations}
\small
\renewcommand{\arraystretch}{1.25}
\setlength{\tabcolsep}{12pt}
\settowidth{\mvcolA}{Nuclear ground state}%
\settowidth{\mvcolB}{\textbf{Generator}}%
\begin{tabular}{@{}l l p{\dimexpr\textwidth-\mvcolA-\mvcolB-4\tabcolsep\relax}@{}}
\toprule
\textbf{Interaction family} & \textbf{Generator} & \textbf{Model variations} \\
\midrule
QE interaction   & GENIE & Valencia~\cite{Nieves}, Llewellyn--Smith~\cite{LlewellynSmith}, SuSAv2~\cite{SuSAv2}, HF-CRPA~\cite{CRPA1,CRPA2,Jachowicz} \\
Nuclear ground state  & GENIE & Local Fermi gas~\cite{Nieves}, global Fermi gas, Bodek--Ritchie~\cite{BodekRitchie}, effective spectral function~\cite{ESF} \\
Nuclear ground state  & NuWro & Local Fermi gas, Bodek--Ritchie~\cite{BodekRitchie}, global Fermi gas, spectral function~\cite{AnkowskiSobczyk} \\
RES interaction  & GENIE & Berger--Sehgal~\cite{BergerSehgal}, KLN~\cite{KLN}, Rein--Sehgal~\cite{ReinSehgal} \\
RES interaction  & NuWro & Ghent hybrid~\cite{GhentHybrid} \nc{(baseline)}, $\Delta$-only, BNL and ANL form factors~\cite{PaschosLalakulich} \\
2p2h             & GENIE & SuSAv2-MEC~\cite{SuSAv2}, Valencia~\cite{Nieves}  \\
\bottomrule
\end{tabular}
\end{table*}

\subsection{Oscillation sensitivity framework}

\pv{Neutrino oscillations are simulated using the GLoBES software~\cite{GLoBES1,GLoBES2} with the publicly available DUNE configuration~\cite{DUNE_GLoBES}.} The configuration corresponds to an exposure of $624$~kt\,MW\,yr, with a $40$~kt fiducial liquid-argon mass, a $1.2$~MW beam and $6.5$ years of running in each horn polarity. The associated systematic uncertainties are implemented using the pull method~\cite{Pull1, Pull2}.
The oscillation parameters are taken from the NuFIT~6.0 global fit~\cite{NuFIT60}. \pv{The impact of cross-section ratio variations on the CP-violation discovery sensitivity, the bias in the fitted $\delta_{\rm CP}$, and the determination of the $\theta_{23}$ octant is investigated.}

\section{Results and Discussion}
\label{sec:results}
\subsection{Energy dependence of the flavour-dependent cross-section ratio}

\begin{figure}[t]
\includegraphics[width=\columnwidth]{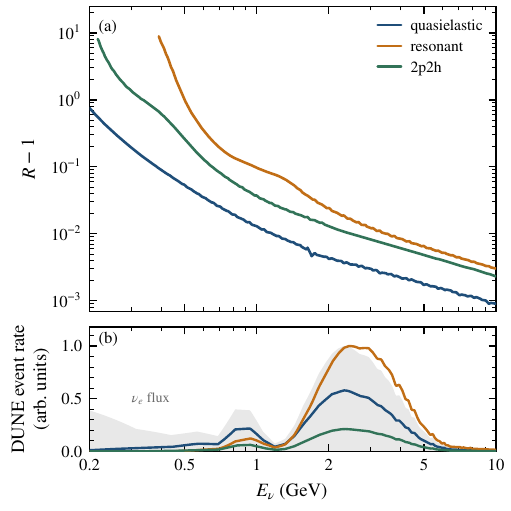}
\caption{Upper panel: $R-1$ as a function of neutrino energy for the quasielastic, resonant and 2p2h charged-current channels on $\Ar$, calculated using GENIE. Lower panel: DUNE event-rate distributions for the three interaction channels, with the DUNE flux shown by
the shaded region and \emph{normalised so that the resonant peak is unity}. The largest flavour-dependent enhancement occurs at low energies, where the event-rate contribution is small.}
\label{fig:rofe_channels}
\end{figure}

This section establishes the energy dependence of \(R\) and identifies the interaction channels that contribute to the flavour-dependent enhancement. The interaction models considered here are taken from GENIE. Figure~\ref{fig:rofe_channels} demonstrates this energy dependence for the quasielastic, resonant and 2p2h channels. The ratio \(R\), defined in Eq.~\eqref{eq:Rdef}, is greater than unity throughout the resolved energy range of each channel, reflecting the kinematic threshold effect arising primarily from the charged-lepton mass difference. Interestingly, resonance production exhibits the largest enhancement. At \(E_\nu=0.5\) GeV, the resonant ratio is \(1.989\), compared with \(1.259\) for 2p2h and \(1.053\) for quasielastic interactions. Thus, the resonant ratio is nearly twice the quasielastic ratio at this energy. The enhancement is strongest at low energies and gradually decreases as the neutrino energy increases, with \(R\) approaching unity. However, the lower panel shows that this large low-energy enhancement occurs in a region where the DUNE event rate is relatively small. This panel normalises all three channels with respect to the resonance channel rather than scaling each channel to its own maximum. As shown in Table~\ref{tab:channel_rate}, only \(3.9\%\) of the flux-weighted resonant event rate lies below \(1\) GeV. Consequently, the large enhancement at low energies has a limited contribution to the flux-integrated ratio.

\begin{table}[t]
\centering
\caption{Characteristics of the DUNE event-rate distributions
for the three interaction channels.}
\label{tab:channel_rate}
\small
\begin{tabular}{lcc}
\toprule
Channel & Median energy & Rate below 1 GeV \\
\midrule
Quasielastic & 2.19 GeV & 20.1\% \\
Resonant     & 2.64 GeV & 3.9\%  \\
2p2h         & 2.38 GeV & 11.1\% \\
\bottomrule
\end{tabular}
\end{table}

\subsection{Where the flavour excess lives}

The DUNE sensitivity studies currently assign an uncertainty to the ratio: $2\%$ at $E_\nu=0.5$ GeV and $1\%$ at $1$ GeV, falling as $1/E_\nu$~\cite{DUNE_sensitivity}. Separately, the far detector physics analysis assigns a $100\%$ variation to the kinematic region that only the electron neutrino can access~\cite{DUNE_sensitivity}. \pv{This section establishes whether the flavour excess $\sigma_{\nu_e}-\sigma_{\nu_\mu}$ lies inside that phase space, and examines the disagreement between the models in that region for resonance interactions.}

For each simulated charged-current resonant event, a muon can reach the same point as an electron in the kinematic phase space of $(q_0,q_3)$ if it satisfies the conditions $E_\ell = E_\nu - q_0 \geq m_\mu$ and $|q_3 - E_\nu| \leq \sqrt{E_\ell^2 - m_\mu^2}$. Events failing either condition are classified as $\nu_e$-unique.

\begin{figure}[t]
\includegraphics[width=\columnwidth]{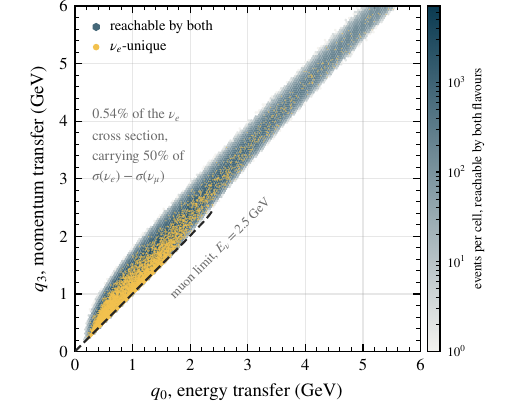}
\caption{Charged-current resonant events in the $(q_0, q_3)$ plane, GENIE
\texttt{AR23\_20i}~\cite{GENIE} on $\Ar$, flat $0.2$--$10$~GeV. Gold points lie in the
region a muon cannot reach, obtained by applying the Technical Design Report's own condition event by event; the dashed curve shows that boundary at $E_\nu = 2.5$~GeV, near the flux peak. This is the phase space to which DUNE assigns a $100\%$ variation. Every $\nue$-unique event is drawn individually while the events reachable by both flavours are shown as a density. The region holds $0.54\%$ of the $\nu_e$ cross section and carries $50\%$ of the flavour excess $\sigma_{\nu_e}-\sigma_{\nu_\mu}$ under flat weighting and $46\%$ under the DUNE appearance flux. About half the excess lies beyond the $\nu_e$-unique region.}
\label{fig:phasespace}
\end{figure}

\pv{Figure~\ref{fig:phasespace} shows that the region containing} $0.54\%$ of the $\nu_e$ cross section carries almost half of the entire flavour excess. The excess is concentrated there by a factor of about $90$ relative to the other part. This is why the Technical Design Report assigns all of DUNE's variation to this region. However, half of the excess lies outside that region, in the phase space that both flavours can access. Integrating over the DUNE flux, the fraction lying outside rises to $54\%$. The sensitivity studies also apply a normalisation uncertainty to the ratio as a whole, which in principle covers the shared region too. Whether it does so in practice depends on its shape and its correlations: whether the assumed \nc{$1/E_\nu$} fall-off matches the energy dependence of the model differences, and whether the assumed anticorrelation between the neutrino and antineutrino modes matches how those differences actually behave.

\begin{figure*}[t]
\centering
\includegraphics[width=\textwidth]{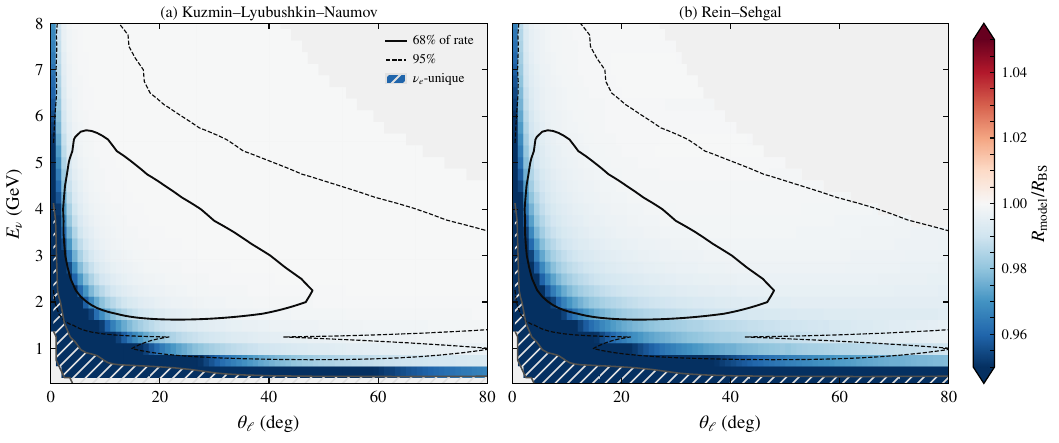}
\caption{The ratio of $\R$ for each
alternative GENIE resonance model to that of Berger--Sehgal, the model the
DUNE tune runs, against neutrino energy and charged-lepton angle, for
charged-current resonant production on $\Ar$: (a)
Kuzmin--Lyubushkin--Naumov (b) Rein--Sehgal. Dividing by
Berger--Sehgal removes the part of $\R$ the models share and leaves only the
disagreement. Solid and dashed contours
enclose $68\%$ and $95\%$ of the DUNE $\nue$ appearance rate; cells holding
less than $1\%$ of the largest cell at their energy carry no rate and are left grey. Hatching marks cells lying mostly inside the phase space the
Technical Design Report treats as $\nue$-unique. Below $20^\circ$ lies $51\%$ of the DUNE $\nue$ rate but $86\%$ ($75\%$) of the difference in the flux-folded ratio for (a) [(b)], while less than $1\%$ of either difference lies inside the $\nue$-unique region.}
\label{fig:resmap}
\end{figure*}

Figure~\ref{fig:resmap} shows where \nc{the model differences} actually sit in kinematics. Each panel shows the ratio of one alternative model (GENIE) to that of Berger--Sehgal (DUNE base configuration), so that only the disagreement remains and everything else cancels out. The disagreement is concentrated in the forward direction: leptons below $20^\circ$ carry around half of the DUNE $\nu_e$ rate. Both alternatives lie below BS essentially everywhere. Exchanging each model's cross-section inside the $\nu_e$-unique region changes $R$ by less than $1\%$ relative to the base model. The central point is therefore that the disagreement lies mostly outside the $\nu_e$-unique region. Two limits apply to this comparison. The maps span $0.25$--$8$~GeV and
$0$--$80^\circ$, outside which the DUNE appearance rate is negligible but not zero; and the decomposition is a statement about three GENIE resonance
models, not about the space of resonance models in general.

\subsection{The uncertainty budget and the cancellation}

\begin{figure}[t]
\includegraphics{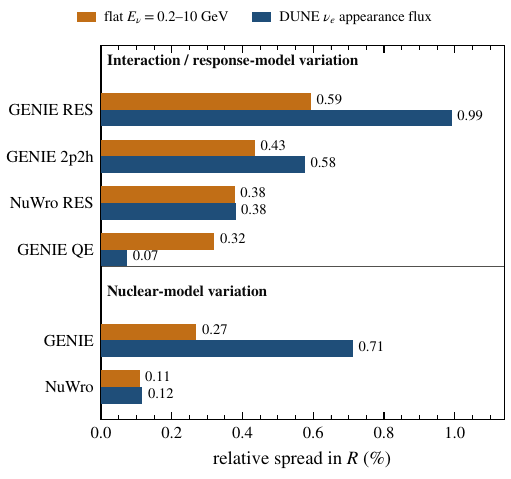}
\caption{Relative spread in the flavour ratio
$\R=\sigma(\nue)/\sigma(\numu)$, defined as
$\delta_\R=(\R_{\max}-\R_{\min})/\R_{\rm nominal}$,
for the model variations listed in Table~\ref{tab:model_variations}.
Results are shown for $\Ar$ under flat $0.2$--$10$~GeV
weighting (upper bar of each pair) and DUNE $\nue$
appearance-flux weighting (lower bar). Flux folding does not
affect all model variations in the same way: the ratio between
the two bars of each pair ranges from $0.23$ to $2.64$.}
\label{fig:budget}
\end{figure}

The central result of this paper is the model dependence of the
flux-averaged $\R$ across different interaction models and neutrino
event generators, as summarised in Table~\ref{tab:model_variations}.
Figure~\ref{fig:budget} shows that resonance production exhibits the largest
interaction-model uncertainty among the channels considered, with a
spread of $1\%$ when folded with the DUNE appearance flux.
Excluding the Rein--Sehgal model, which does not account for the
charged-lepton mass effects, the spread between the remaining two GENIE models, which differ only in their treatment of the charged-lepton mass, reduces to $0.41\%$. When the comparison is extended to the
inclusive charged-current cross section, the spread further decreases
to $0.28\%$. Flux folding increases the resonance-model spread by a
factor of $1.67$. This effect has no universal direction across the
model variations: it increases the spread for some and decreases it for
others. The spreads relevant to DUNE oscillation studies should
accordingly be evaluated directly under the appearance flux rather than
inferred from flat-spectrum results.

\begin{figure}[t]
\includegraphics{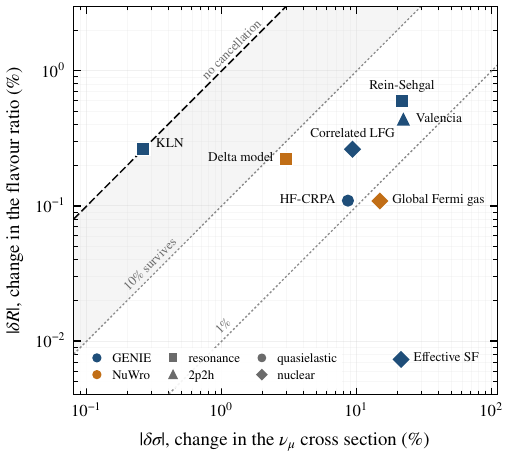}
\caption{Relative change in the flavour ratio plotted against the
relative change in the $\numu$ cross section for different model
variations on $\Ar$, using a flat neutrino energy spectrum from
$0.2$ to $10$~GeV. The dotted diagonal lines represent constant
values of the transmitted fraction. Different colours indicate
the event generators, while squares, triangles, circles and
diamonds represent resonance, 2p2h, quasielastic and nuclear
ground-state variations, respectively. The complete list of
variations is given in Table~\ref{tab:full_variations}. No variation lies within the
shaded region between the $10\%$ and $100\%$ lines. The KLN
variation lies close to the $100\%$ line, with a transmitted
fraction of $99.7\%$.}
\label{fig:cancellation}
\end{figure}

Since the differences between electron- and muon-neutrino interactions
arise primarily from the charged-lepton mass and its associated effects
on the leptonic contribution and available phase space, much of the
impact of interaction-model variations cancels when forming the
cross-section ratio. Figure~\ref{fig:cancellation} quantifies this cancellation. \pv{For each model variation considered in this work, two quantities are recorded:}
the relative change in the absolute $\numu$ cross section and the
relative change in $\R$. The transmitted fraction, defined as
\begin{equation}
T \equiv \left|\frac{\delta R/R}{\delta \sigma/\sigma}\right|,
\end{equation}
quantifies how much of the relative change in the cross section is
retained in the ratio. In Fig.~\ref{fig:cancellation}, selected variations are labelled,
while the remaining variations are shown without labels; Table~\ref{tab:full_variations}
provides the corresponding identification of all variations.
Most variations transmit less than $10\%$ of their relative
cross-section change to the ratio, indicating substantial
cancellation. The only variation exceeding this threshold is KLN,
for which the $\numu$ cross section changes by only $0.26\%$,
while $\R$ changes by $0.262\%$. The corresponding transmitted
fraction is approximately $100\%$, indicating that almost none of
this variation cancels in the ratio. Overall, these results
demonstrate that most of the interaction-model variations considered
here are substantially reduced when forming the flavour-dependent
cross-section ratio.

\begin{table*}[t]
\centering
\caption{Summary of all interaction-model and nuclear-model variations
considered in this work. $\delta\sigma/\sigma$ is the relative change
in the absolute $\numu$ charged-current cross section and
$\delta\R/\R$ is the relative change in the flavour ratio, both on
$\Ar$ under a flat $0.2$--$10$~GeV spectrum. $T$ is the transmitted
fraction $|(\delta\R/\R)/(\delta\sigma/\sigma)|$. Entries below the
measured seed-replica floor are given as limits.}
\label{tab:full_variations}
\small
\begin{tabular}{ll lrrr}
\toprule
Variation & Generator & Channel &
$\delta\sigma/\sigma$ (\%) &
$\delta\R/\R$ (\%) & $T$ (\%) \\
\midrule
\multicolumn{6}{c}{\textbf{Interaction-model variations}} \\
\midrule
Rein--Sehgal & GENIE & RES & $-21.581$ & $-0.593$ & $2.7$ \\
Kuzmin--Lyubushkin--Naumov & GENIE & RES & $+0.263$ & $-0.262$ & $99.7$ \\
\addlinespace[2pt]
Valencia 2p2h & GENIE & 2p2h & $-22.126$ & $+0.435$ & $2.0$ \\
\addlinespace[2pt]
Llewellyn--Smith & GENIE & QE & $+4.341$ & $-0.321$ & $7.4$ \\
HF--CRPA & GENIE & QE & $+8.596$ & $-0.109$ & $1.3$ \\
SuSAv2 & GENIE & QE & $+2.494$ & $-0.077$ & $3.1$ \\
CRPA vs.\ HF (RPA) & GENIE & QE & $-2.723$ & $+0.013$ & $0.5$ \\
\addlinespace[2pt]
$\Delta$-only & NuWro & RES & $-2.979$ & $+0.221$ & $7.4$ \\
Paschos--Lalakulich BNL~\cite{PaschosLalakulich} & NuWro & RES & $-3.622$ & $+0.157$ & $4.3$ \\
Paschos--Lalakulich ANL~\cite{PaschosLalakulich} & NuWro & RES & $-14.938$ & $<0.15$ & $<1.0$ \\
$C_5^A = 1.07$ & NuWro & RES & $-5.349$ & $<0.15$ & $<2.7$ \\
$M_A = 0.84$ GeV & NuWro & RES & $-6.640$ & $<0.15$ & $<2.2$ \\
$C_5^A = 1.31$ & NuWro & RES & $+5.785$ & $<0.15$ & $<2.5$ \\
\midrule
\multicolumn{6}{c}{\textbf{Nuclear-model variations}} \\
\midrule
Correlated local Fermi gas~\cite{Nieves} & GENIE & -- & $-9.295$ & $+0.262$ & $2.8$ \\
Bodek--Ritchie~\cite{BodekRitchie} & GENIE & -- & $-2.266$ & $+0.067$ & $3.0$ \\
Effective spectral function~\cite{ESF} & GENIE & -- & $-21.281$ & $-0.007$ & $0.0$ \\
\addlinespace[2pt]
Global Fermi gas & NuWro & -- & $+14.814$ & $-0.109$ & $0.7$ \\
No spectral function~\cite{AnkowskiSobczyk} & NuWro & -- & $+15.483$ & $-0.100$ & $0.6$ \\
Bodek--Ritchie~\cite{BodekRitchie} & NuWro & -- & $+18.211$ & $-0.074$ & $0.4$ \\
\bottomrule
\end{tabular}
\end{table*}

Table~\ref{tab:full_variations} lists every variation considered, with its relative change in the absolute $\numu$ charged-current cross section, its relative change in the flavour ratio and the resulting transmitted fraction, for a flat $0.2$--$10$~GeV spectrum on $\Ar$. Several variations change the absolute cross section by more than $20\%$ while their impact on the flavour ratio stays below $0.6\%$. KLN is notable twice over: it is the one variation that does not cancel, and the one that differs from its baseline in the treatment of the charged-lepton mass.

A further cancellation occurs when comparing the neutrino and
antineutrino horn modes through the double ratio
$RR=\R/\bar{\R}$, where $\bar{\R}=\sigma(\bar{\nu}_e)/\sigma(\bar{\nu}_\mu)$.
This cancellation is partial: under DUNE appearance-flux weighting,
the resonance-model spread decreases from $1.0\%$ in $\R$ to
$0.58\%$ in $RR$, both quoted as the relative spread
$(X_{\max}-X_{\min})/X_{\rm nominal}$ defined in Fig.~\ref{fig:budget}. However, a substantial fraction of the
flavour effect remains, particularly in the energy region relevant
to DUNE. The double-ratio analysis is presented in Appendix~\ref{app:doubleratio}.

\subsection{Impact on DUNE oscillation physics}

\begin{figure}[t]
\includegraphics{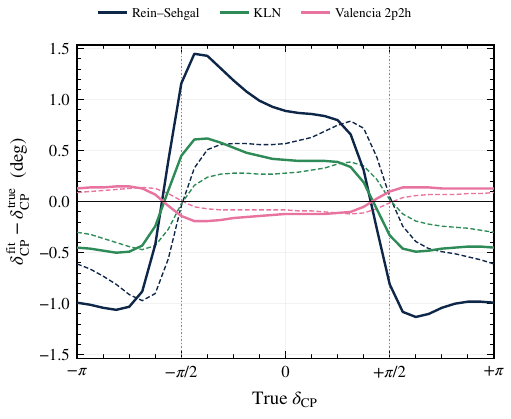}
\caption{Bias in the fitted $\delta_{\rm CP}$ as a function of
its true value for different cross-section ratio variations,
using the DUNE GLoBES configuration of Ref.~\cite{DUNE_GLoBES}.
Solid curves show the results obtained using the energy-dependent
$\delta R(E_\nu)/R$, while dashed curves correspond to the
equivalent constant shifts obtained from the flux-averaged ratios.
The three models shown are Rein--Sehgal, KLN and Valencia 2p2h.
Dotted vertical lines indicate maximal CP violation at
$\delta_{\rm CP}=\pm\pi/2$.}
\label{fig:dcpbias}
\end{figure}

As discussed earlier, the model dependence of the cross-section ratio
between the two neutrino flavours implies that any uncertainty in this
ratio can shift the predicted electron-neutrino appearance rate,
thereby affecting the oscillation sensitivity of the experiment.
\pv{To evaluate this effect, the publicly released DUNE GLoBES configuration is loaded twice:} once with the nominal cross sections and
once with the cross-section columns scaled according to the shifts
predicted by a given interaction model. The shifted configuration is
used to generate the data at a chosen true value of $\delta_{\rm CP}$,
which is then fitted using the nominal configuration. The displacement
of the best-fit value from the true value is taken as the resulting
bias. It is important to note that $\theta_{13}$ is marginalised within the
reactor constraint $\sin^2\theta_{13} = 0.02195 \pm 0.00056$~\cite{NuFIT60, DayaBay} rather than held
fixed or left free. This prevents an overestimation
of the bias, since a shift in the $\nue$ event-rate normalisation is
strongly degenerate with $\theta_{13}$; leaving $\theta_{13}$ entirely free
would instead absorb almost all of the shift and understate it. \pv{Furthermore, the inclusive cross-section shift predicted by each model is used rather than the individual channel-dependent shifts.} \pv{For each model, two types of cross-section variations are considered:}
(i) a constant shift corresponding to its flux-averaged ratio, and
(ii) the energy-dependent relative shift, $\delta R(E_\nu)/R$,
applied independently in each energy bin. \pv{Comparing the two isolates the effect of the energy dependence of the cross-section ratio.} Figure~\ref{fig:dcpbias} shows the bias as a
function of the true $\delta_{\rm CP}$ for the three models (two
resonance models and one 2p2h model) that exhibit the largest impact
on the cross-section ratio, as listed in Table~\ref{tab:full_variations}.

\begin{figure}[t]
\includegraphics{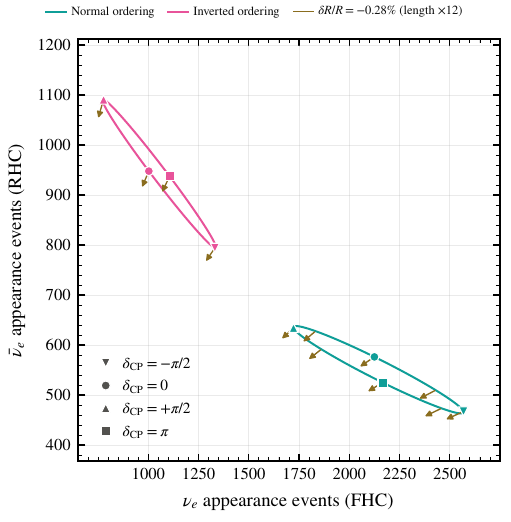}
\caption{Expected $\nue$ and $\nuebar$ appearance event counts
for the DUNE GLoBES configuration of Ref.~\cite{DUNE_GLoBES}.
The curves show the bi-event loci as $\dcp$ varies for the
normal and inverted mass orderings. Markers indicate selected
values of $\dcp$, with the direction of its variation shown
along each curve. Arrows represent the displacement caused
by the Rein--Sehgal cross-section ratio shift of $-0.28\%$,
magnified by a factor of $12$ for visibility. A displacement
along the curve can mimic a change in $\dcp$, while a
displacement across it leads to a loss of sensitivity.
The median alignment between the displacement and the local
tangent is $0.90$ for the normal ordering and $0.36$ for the
inverted ordering.}
\label{fig:bievent}
\end{figure}

For Rein--Sehgal, the constant shift produces a bias of $1.0^\circ$,
while using the model's energy-dependent $\delta R(E_\nu)/R$
increases it to $1.5^\circ$. A similar increase is observed for
KLN ($0.5^\circ$ to $0.6^\circ$) and Valencia
($0.1^\circ$ to $0.2^\circ$). This shows that the energy
dependence of the cross-section ratio plays an important role in
determining the CP bias. A constant normalisation shift can be
partly absorbed by the fit through its normalisation parameters,
whereas an energy-dependent distortion is more difficult to
accommodate. Interestingly, the bias is not largest at
$\delta_{\rm CP}=0$ or $\pi$, despite the stronger dependence
of the appearance rate on the CP phase there. This is because
the cross-section variation shifts the neutrino and antineutrino
appearance rates together, whereas changes in $\delta_{\rm CP}$
affect them differently. This interplay is illustrated by the
bi-event plot in Fig.~\ref{fig:bievent}.

Figure~\ref{fig:bievent} illustrates the effect of cross-section
ratio variations in the bi-event plane, where the number of
$\nue$ appearance events is plotted against the number of
$\nuebar$ appearance events. Varying $\dcp$ traces a closed
curve for each mass ordering. A change in the cross-section
ratio shifts the predicted event rates in both samples in the
same direction. For the normal mass ordering, the cross-section-induced
displacement is largely aligned with the local tangent to the
curve. The alignment decreases near $\dcp=\pm\pi/2$, where the curve changes direction rapidly. This explains why the cross-section variation primarily produces a bias in $\dcp$, while its contribution to the loss
of sensitivity is comparatively smaller. The geometry is different for the inverted mass ordering. In this case, the displacement is predominantly across the curve, suggesting a larger impact
on sensitivity than on the fitted CP phase. However, the oscillation sensitivity and bias calculations presented in this work use the normal mass ordering and have not been repeated for the inverted ordering. \pv{This comparison is therefore presented as a geometric observation rather than a quantitative sensitivity result.}

\nc{The complementary case, in
which the ratio is not shifted but is instead allowed to float as a nuisance
parameter, together with the corresponding effect on the $\theta_{23}$ octant
determination, is presented in Appendix~\ref{app:additional_sensitivities}:
the loss in peak CP-violation significance is at most $0.07\sigma$ for the
spread found here, and the largest octant bias is about $10\%$ of the
expected DUNE resolution in $\sin^2\theta_{23}$.}

\section{Summary and Conclusion}
\label{sec:discussion}

The flavour-dependent cross-section ratio, $R=\sigma_{\nu_e}/\sigma_{\nu_\mu}$, is greater than unity across the resolved energy range, with the largest enhancement observed in resonance production. At $E_\nu=0.5$ GeV, the resonant ratio reaches $1.989$, compared with $1.259$ for 2p2h and $1.053$ for QE interactions. However, only $3.9\%$ of the DUNE flux-weighted resonant event rate lies below $1$ GeV, limiting the contribution of this large low-energy enhancement to the flux-averaged ratio. In addition, the $\nu_e$-unique phase space accounts for only $0.54\%$ of the total $\nu_e$ cross section, while contributing $50.2\%$ of the flavour excess under flat weighting and $45.8\%$ under the DUNE appearance flux. In contrast, less than $1\%$ of the resonance-model differences considered lies in this region, indicating that the central flavour excess and the model disagreement have different phase-space origins.

The model dependence of the flux-averaged ratio is largest for resonance production, with a spread of $1\%$ under DUNE appearance-flux weighting. Excluding Rein--Sehgal, the spread between Berger--Sehgal and KLN reduces to $0.41\%$, while the inclusive charged-current spread is $0.28\%$. It should be noted that this spread does not represent a complete estimate of the theoretical uncertainty associated with resonance production. It is obtained from a limited set of model variations implemented in GENIE and NuWro. Including additional resonance models from generators such as NEUT~\cite{NEUT}, which now provides a dynamical coupled-channels treatment~\cite{DCC} and GiBUU~\cite{GiBUU} could change the estimated spread. A comprehensive comparison across these generators and their respective models is beyond the scope of the present work. \pv{Substantial cancellation of interaction-model variations is also observed when forming the ratio:} most variations transmit less than $10\%$ of their relative cross-section change to $R$. KLN is an exception, with a transmitted fraction of approximately $100\%$. These results demonstrate that variations in the individual cross sections do not necessarily translate into comparable variations in their ratio. The quoted spreads represent the model dependence within the set of configurations considered and should not be interpreted as a complete theoretical uncertainty.

\pv{Finally, for DUNE oscillation physics, the energy dependence of the cross-section ratio is found to produce a larger CP bias than an equivalent constant shift.} For Rein--Sehgal, the bias increases from $1.0^\circ$ to $1.5^\circ$ when the energy-dependent variation is used. Corresponding increases are observed for KLN ($0.5^\circ$ to $0.6^\circ$) and Valencia 2p2h ($0.1^\circ$ to $0.2^\circ$). The bi-event analysis further indicates that, for the normal mass ordering, the cross-section-induced displacement is largely aligned with the $\delta_{\rm CP}$ trajectory, with a median alignment of $0.90$. The corresponding value for the inverted ordering is $0.36$, although its oscillation sensitivity has not been quantitatively evaluated in this study. \pv{Overall, these findings show that although much of the interaction-model dependence cancels} in the flavour ratio, its residual energy dependence can still affect the extraction of oscillation parameters. However, the magnitude of these effects is small compared with the overall uncertainty levels considered in DUNE. Therefore, the present study primarily provides a quantitative assessment of the impact of flavour-dependent cross-section variations, rather than suggesting a significant limitation to DUNE's oscillation sensitivity. A more complete treatment incorporating near-detector constraints, detector thresholds, selection effects and correlated interaction uncertainties would be an important direction for future work. The DUNE near detector will itself record a large number of $\nu_e$ interactions, which offers a direct experimental handle on this ratio study.

This work relies exclusively on publicly available information, namely the
published DUNE design reports and sensitivity studies and the publicly
released DUNE GLoBES configuration. It represents the views of the author and
not those of the DUNE collaboration.


\begin{acknowledgments}
I acknowledge the support of the National Institute of Science
Education and Research Bhubaneswar (NISER), and Homi Bhabha National Institute
(HBNI), Mumbai. I am grateful to Dr.~Stephen Dolan for useful discussions and
suggestions that materially improved this work, and to the authors of
Ref.~\cite{Dieminger} more broadly, whose study this work takes as its
starting point. Any errors remain my own.
\end{acknowledgments}

\appendix

\section{CP-violation and octant sensitivity}
\label{app:additional_sensitivities}

\pv{In the main analysis, the bias in the fitted $\delta_{\rm CP}$ arising from cross-section ratio variations was studied.} \pv{Here, the complementary case is considered, in which the ratio is treated as an uncertain quantity and allowed to vary as a nuisance parameter in the fit.}

\begin{figure}[t]
\includegraphics{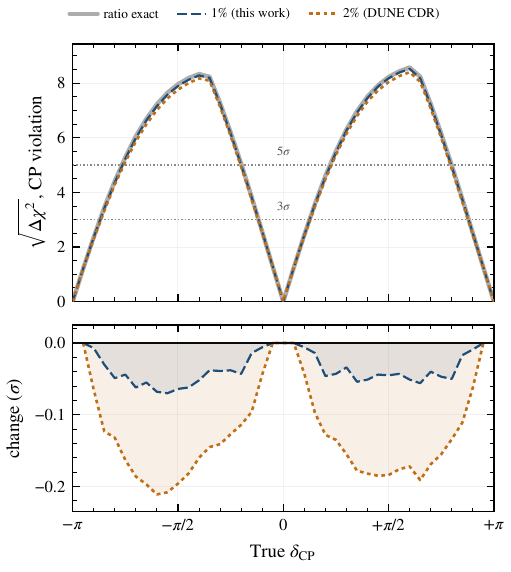}
\caption{CP-violation discovery sensitivity for the DUNE GLoBES
configuration of Ref.~\cite{DUNE_GLoBES}, with the $\nue/\numu$
cross-section ratio known exactly and with it allowed to vary within
$1\%$ and $2\%$, corresponding to the spread obtained in this work
and the value assumed in Ref.~\cite{DUNE_CDR}, respectively.}
\label{fig:cpv}
\end{figure}

Figure~\ref{fig:cpv} shows the CP-violation discovery sensitivity for three cases: the flavour ratio known exactly, and allowed to vary within $1\%$ and within $2\%$. The peak significance decreases from $8.57\sigma$ to $8.52\sigma$ and $8.40\sigma$, respectively. Thus, the corresponding losses at the peak are $0.05\sigma$ and $0.17\sigma$. Across the full range of $\delta_{\rm CP}$, the maximum losses are $0.07\sigma$ and $0.21\sigma$, respectively. These results indicate that the uncertainty in the flavour ratio has a relatively small effect on the CP-violation discovery sensitivity for the variations considered here.

\pv{The impact of cross-section ratio variations on the determination of the $\theta_{23}$ octant is also investigated.} Since the octant sensitivity is obtained primarily through the appearance channel, variations in the $\nu_e$ cross section can affect the fitted value of $\theta_{23}$. \pv{The fit is repeated by scanning $\sin^2\theta_{23}$ across both octants,} while allowing $\delta_{\rm CP}$ to vary and marginalising over $\theta_{13}$ with the reactor constraint~\cite{DayaBay}.

Excluding the region of maximal mixing, where the octant cannot be distinguished, the largest bias in $\sin^2\theta_{23}$ is $1.2\times10^{-3}$ for the constant cross-section shift and $1.4\times10^{-3}$ when the energy dependence is included. The impact on the $\theta_{23}$ octant is however, relatively small compared with the expected DUNE resolution. As in the case of $\delta_{\rm CP}$, the energy-dependent cross-section variation produces a larger bias than the constant shift. 

\section{The double ratio}
\label{app:doubleratio}

\begin{figure}[t]
\includegraphics{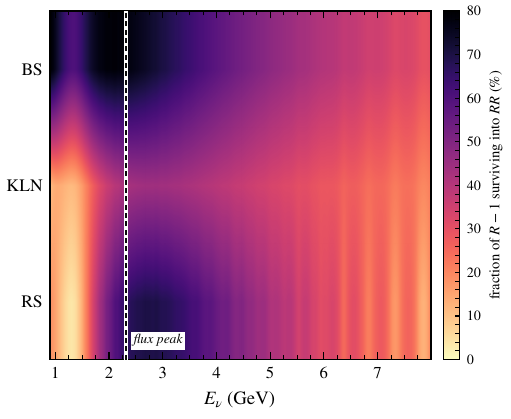}
\caption{The fraction of the flavour effect surviving in the double ratio,
$|RR-1|/|\R-1|$, for the three resonance models: BS (Berger--Sehgal),
KLN (Kuzmin--Lyubushkin--Naumov) and RS (Rein--Sehgal). The dashed line
marks the DUNE $\nue$ appearance-flux peak at $2.32$~GeV. At this energy,
the surviving fractions are $76\%$, $43\%$ and $69\%$ for BS, KLN and RS,
respectively, compared with $31\%$, $22\%$ and $22\%$ at $8$~GeV.}
\label{fig:double_ratio}
\end{figure}

DUNE will operate with both neutrino and antineutrino horn configurations.
Therefore, in addition to the individual flavour ratios, it is useful to
consider the double ratio
\begin{equation}
RR \;=\; \frac{\R}{\bar{\R}}
   \;=\; \frac{\sigma(\nue)/\sigma(\numu)}
              {\sigma(\bar\nu_e)/\sigma(\bar\nu_\mu)} ,
\end{equation}
where $\R$ and $\bar{\R}$ denote the flavour ratios in neutrino and
antineutrino mode, respectively. The charged-lepton mass effects that
drive these ratios away from unity are present in both modes, so part of
their contribution cancels when forming $RR$. The remaining difference
can still affect the predicted appearance rates and the resulting
$\dcp$ measurement.

\pv{This double ratio is evaluated using the three resonance models in GENIE.}
The cancellation is real but partial, and is weaker under DUNE
appearance-flux weighting than under a flat spectrum: the resonance-model
spread falls from $1.0\%$ in $\R$ to $0.58\%$ in $RR$ under
appearance-flux weighting, and from $0.59\%$ to $0.24\%$ under flat
weighting, using the relative definition of Fig.~\ref{fig:budget} throughout. All three models give $RR<1$, while both $\R$ and $\bar{\R}$ remain above unity. Figure~\ref{fig:double_ratio} shows that the fraction of the
flavour effect surviving in $RR$ is largest in the energy region populated
by the DUNE appearance flux and decreases towards higher energies. Therefore, the flux-averaged cancellation can overestimate how much cancellation occurs at DUNE-relevant energies. The double ratio is presented here for interpretation and is not used as an input to the oscillation sensitivity calculations. The double-ratio study covers GENIE only and omits the corresponding NuWro comparison.

\FloatBarrier
\clearpage

\bibliography{refs}

\end{document}